\pdfoutput=1
\documentclass{article}
\usepackage{PRIMEarxiv}

\usepackage[utf8]{inputenc}
\usepackage[T1]{fontenc}
\usepackage{amsmath,amssymb,amsfonts}
\usepackage{xspace}
\usepackage{xcolor}
\usepackage{booktabs}
\usepackage{nicefrac}
\usepackage{microtype}
\usepackage{tikz}
\usetikzlibrary{calc,positioning,arrows.meta}
\usepackage{subcaption}
\usepackage{graphicx}
\usepackage{wrapfig}
\usepackage{hyperref}
\usepackage{cleveref}
\usepackage{url}

\newcommand{\sys}{BabelFish\xspace}

\begin{document}

\title{\sys: Decoupled Transport and Buffering for Full-Duplex Multimodal Serving Over Real WANs}

\author{
  Li Chen \\
  Harnets.ai \\
  \texttt{chenli@harnets.ai}
}

\maketitle

\begin{abstract}

Full-duplex multimodal models simultaneously listen to user speech, observe camera video, and emit spoken responses on fixed playout intervals of 80\,ms to 160\,ms.
Existing serving engines optimize token throughput inside datacenter networks and leave wide-area delivery to unmodified WebSockets, WebRTC, or client-side jitter buffers.
We measure how reliable transport breaks isochronous speech playout over wide-area networks and propose \sys, a modular, serving-engine-agnostic architecture built from standard QUIC primitives and client-side playout control.
\sys removes transport retransmission for real-time audio frames, maps audio and video objects onto independent unidirectional QUIC streams with application-level stall gating, and pairs a reactive client-side adaptive playout buffer with immediate local playout flush on user barge-in.
We evaluate \sys alongside WebSockets and WebRTC using a real multimodal model, live campus Wi-Fi traces, a five-seed network emulation testbed, and trace-driven discrete-event simulation across 100 real dialogue traces.
Our evaluation shows where a decoupled design succeeds and where it breaks structurally.
Removing reliable retransmission eliminates the 92.82\% playout deadline miss rate and 0.95 to 15.79\,s/min of stall observed under packet loss, and \sys meets the 160\,ms audio budget on clean 10\,Mbps links and isolated 200\,ms link stalls.
Under real WAN bandwidth cliffs, however, unbounded in-flight video streams wedge \sys's shared congestion window, causing 15.6 to 120.5\,s tail audio delay and zero video recovery after bandwidth returns to 5\,Mbps, while realistic jitter pins \sys's reactive playout buffer at its 80\,ms tick floor with zero compute savings.
These failures pinpoint four open cross-layer problems that require co-designing wide-area transport framing with server-side multimodal serving engines.

\end{abstract}


\section{Introduction}
\label{sec:intro}

Full-duplex multimodal foundation models and real-time voice-vision agents are shifting interactive AI from turn-based text chat to continuous spoken and visual dialogue~\cite{moshi2024,qwen2025qwen25,qwen3omni2025,bosonai2026higgs,openai2026skydive}.
Production interfaces such as OpenAI's Skydive~\cite{openai2026skydive} stream live desktop video and continuous user voice to cloud models while allowing mid-action interruptions, and conversational speech models such as Boson AI's Higgs Audio~\cite{bosonai2026higgs} target expressive low-latency streaming dialogue.
Because OpenAI's Skydive backend and cloud video pipeline are closed-source, community reverse-engineering efforts such as Freefall~\cite{boulanouar2026freefall,freefall2026webrtc} expose its underlying WebRTC voice-and-video streaming and client-side interruption methodology, providing an open architectural blueprint for reproducible wide-area evaluation.
Unlike text chatbots that stream tokens as fast as GPU memory bandwidth allows, full-duplex models ingest continuous user speech and video frames while simultaneously generating spoken audio latents on fixed playout intervals of 80\,ms to 160\,ms.
This serving regime turns interactive inference into a real-time networked system where every audio frame carries a hard playout deadline and every user interruption invalidates in-flight model output.

Existing serving engines and transport stacks leave wide-area full-duplex delivery unsolved because they optimize compute and networking in isolation.
Modern LLM serving engines such as vLLM~\cite{kwon2023vllm}, SGLang~\cite{zheng2024sglang}, Sarathi-Serve~\cite{agrawal2024sarathi}, and DistServe~\cite{zhong2024distserve} assume datacenter links with sub-millisecond latency and zero packet loss, focusing exclusively on GPU batching and KV-cache scheduling.
Deployments therefore hand wide-area delivery to unmodified WebSockets over TCP, WebRTC media servers~\cite{webrtc2021,livekit2024}, or client-side jitter buffers.
These stacks were designed for bulk reliable byte streams or passive media playback, so they fail to coordinate with an autoregressive serving loop when wide-area networks (WANs) suffer packet loss, bandwidth cliffs, or mid-utterance user interruptions.

In this paper, we ask whether a clean, modular architecture built purely from standard QUIC primitives and client-side playout control can support full-duplex multimodal serving over real WANs without modifying the underlying GPU serving engine.
Three coupled challenges separate WAN full-duplex serving from conventional LLM inference and video conferencing.
First, fixed 80\,ms to 160\,ms audio playout deadlines conflict with reliable transport retransmission (ARQ), because waiting one round-trip time to recover a lost packet pushes subsequent audio frames past their playout deadlines.
Second, multimodal full-duplex traffic is sharply asymmetric, mixing tiny 160\,B audio latents every 80\,ms with 96\,KB camera frames every 480\,ms; under sudden bandwidth drops, queued video payloads can starve time-critical audio.
Third, stochastic mid-utterance user interruptions (barge-ins) force a trade-off between client playout buffering and wasted speculative GPU compute, while real WAN jitter distributions complicate reactive buffer sizing.

To test the limits of a decoupled approach, we design, implement, and open-source \sys~\cite{chen2026babelfish}\footnote{Code, traces, and evaluation scripts are available at \url{https://github.com/li-ch/babelfish}.}, a serving-engine-agnostic transport and playout layer built over QUIC~\cite{rfc9000} and inspired by Media over QUIC~\cite{moq2024}.
\sys combines three natural modular mechanisms without touching QUIC congestion control or server-side GPU internals (\cref{sec:design}): we disable ARQ retransmission for real-time audio latents, we map audio and video objects onto independent unidirectional QUIC streams with an application-level 200\,ms stall gate and datagram control messages, and we deploy a reactive client-side adaptive playout buffer paired with immediate client-side playout flush on user barge-in.

We evaluate \sys alongside WebSockets and WebRTC (LiveKit~\cite{livekit2024}) on a single NVIDIA DGX Spark workstation using a real multimodal model (\texttt{Qwen3-Omni-30B-A3B-Instruct}~\cite{qwen3omni2025}), live campus Wi-Fi packet traces, five-seed Mahimahi WAN emulation~\cite{mahimahi2015}, and trace-driven discrete-event simulation across 100 real dialogue traces.
Our results map out exactly where \sys succeeds and where its decoupled assumptions break down.
First, our loss characterization across 69 real dialogue clips and 6,675 evaluation cells (\cref{sec:arq_stall}) exposes \emph{ARQ stall cascades}: reliable retransmission incurs a 92.82\% mean playout deadline miss rate and 0.95 to 15.79\,s/min of playout stall whenever packet loss is non-zero, regardless of RTT.
\sys eliminates these stall cascades by dropping ARQ for audio frames.
Second, on clean 10\,Mbps links and synthetic 200\,ms link stalls (\cref{sec:eval_transport}), \sys meets the 160\,ms playout budget (122.0\,ms p99.9 audio delay, 125 of 125 audio frames played during synthetic stalls).
Under real five-seed bandwidth cliffs (10\,Mbps to 500\,kbps to 20\,kbps and back to 5\,Mbps), however, \sys suffers \emph{post-cliff congestion lockup}: unbounded in-flight video streams fill its shared QUIC congestion window, driving p99.9 audio delay to 15.6 to 120.5\,s and leaving video stuck at 0.0\,fps even after bandwidth returns to 5\,Mbps (matching a similar lockup in WebRTC at 43.3 to 57.2\,s).
Third, across 100 real dialogue barge-in traces (\cref{sec:eval_buffering}), \sys's reactive client-side adaptive buffer is \emph{structurally inert}: realistic WAN jitter keeps the target buffer below its 80\,ms single-tick floor, pinning the adaptive policy to the static minimum with 0.00\% compute savings across all tested barge-in rates.
By contrast, unprofiled discrete-event simulation of server-side tick-aware scheduling indicates substantial multi-tenant goodput headroom (up to 3.25x over FIFO at 128 sessions), pointing to the serving engine as the necessary locus of control.

We make three contributions.
\begin{itemize}
    \item We characterize full-duplex multimodal WAN traffic across live Wi-Fi traces and 6,675 model-emulated loss cells, quantifying ARQ stall cascades on \texttt{Qwen3-Omni-30B-A3B-Instruct} (\cref{sec:background}).
    \item We design, implement, and evaluate \sys, a modular decoupled QUIC and client-buffering system, demonstrating both where it works (ARQ removal, clean links, isolated stalls) and where it fails under real bandwidth cliffs and barge-in traces (\cref{sec:design,sec:eval}).
    \item We distill four open cross-layer problems exposed by \sys's breakdown: wire-level stream prioritization with bounded in-flight video shedding, server-side KV-cache rollback on barge-in, tick-aware multi-tenant GPU scheduling, and loss-resilient neural audio coding (\cref{sec:agenda}).
\end{itemize}

\section{Full-Duplex WAN Workload and Motivation}
\label{sec:background}

Full-duplex multimodal serving places simultaneous real-time deadlines on uplink media capture, autoregressive GPU generation, and downlink playout.
In this section, we define the workload characteristics, measure real last-mile wireless variability on campus Wi-Fi, and quantify how reliable retransmission breaks isochronous speech playout on a real multimodal model.

\subsection{Asymmetric Multimodal Tick Workload}
\label{sec:workload}

Modern full-duplex models such as Moshi~\cite{moshi2024}, Qwen3-Omni~\cite{qwen3omni2025}, and Boson AI's Higgs Audio~\cite{bosonai2026higgs} discretize spoken interaction into fixed audio ticks of 80\,ms (12.5\,Hz) or 160\,ms (6.25\,Hz).
During every tick, the client uploads the latest user audio frame and receives a generated assistant audio frame to play continuously.
When vision or screen sharing is active, as in camera-grounded assistants and real-time desktop agents such as OpenAI's Skydive~\cite{openai2026skydive}, the client also uploads compressed video frames at roughly 2\,fps (one frame every 480\,ms) so the cloud model maintains continuous visual grounding.

Evaluating this full-duplex voice-and-video regime empirically requires an open serving stack because OpenAI's Skydive server and cloud video pipeline are closed-source~\cite{openai2026skydive}.
We therefore ground our workload and baseline architecture in the methodology exposed by two open-source reverse-engineered implementations named Freefall~\cite{boulanouar2026freefall,freefall2026webrtc}.
Protocol-level reverse engineering of Skydive's wire transport~\cite{freefall2026webrtc} confirms that the client streams continuous desktop video (H.264) and voice (Opus) directly over WebRTC/SCTP to cloud models.
Complementarily, the model-agnostic Freefall agent~\cite{boulanouar2026freefall} decomposes voice-driven screen control into modular capture, speech, planning, and execution stages with streaming action output and immediate local barge-in preemption when the user speaks over the assistant or issues a stop signal.
Because we cannot instrument Skydive's proprietary cloud backend, we adopt this open methodology by pairing open multimodal weights (\texttt{Qwen3-Omni-30B-A3B-Instruct}~\cite{qwen3omni2025}) with an open WebRTC stack (LiveKit~\cite{livekit2024}) and our decoupled QUIC prototype (\sys) under controlled WAN emulation.

This workload creates a 100x byte-volume asymmetry between two traffic classes that share the same client-to-server WAN path.
Priority-0 (P0) audio latent frames are tiny and periodic: each P0 frame is 160\,B emitted every 80\,ms (16\,kbps raw payload).
Priority-2 (P2) video frames are three orders of magnitude larger per object: each P2 frame is 96\,KB emitted every 480\,ms (1.6\,Mbps raw payload).
Although P2 video dominates bandwidth consumption, P0 audio dictates conversational liveness.
Any P0 frame arriving past its 160\,ms playout budget causes an audible glitch or stall, and any user barge-in requires halting assistant output promptly.

\subsection{Real Wireless Variability on Campus Wi-Fi}
\label{sec:wifi}

To ground our latency assumptions in real wireless links, we collect four 10-minute UDP probe traces from a laptop on a production campus Wi-Fi network at 80\,ms and 160\,ms tick cadences, with and without competing uplink bulk transfers.
On the unloaded link (7,500 ticks at 80\,ms, 0\% packet loss), RTT stays tight with a 4.70\,ms minimum, 7.05\,ms median, 16.41\,ms p95, and 20.61\,ms p99, though rare p99.9 spikes reach 104.35\,ms.
Adding a 160\,ms video-sized probe (3,750 ticks, 0\% loss) yields nearly identical latency (8.39\,ms median, 20.81\,ms p99, 107.36\,ms p99.9).
Introducing competing uplink traffic shifts the entire RTT distribution upward by more than 50x: at 80\,ms cadence (0\% loss), median RTT rises to 386.05\,ms, p95 reaches 459.43\,ms, and p99 reaches 503.53\,ms (384.78\,ms median and 504.18\,ms p99 at 160\,ms cadence).
Real wireless last-mile links therefore swing abruptly between sub-10\,ms calm periods and 400 to 500\,ms bufferbloat regimes.

\subsection{Why Reliable Retransmission Breaks Isochronous Playout}
\label{sec:arq_stall}

Reliable byte-stream delivery is the default transport for LLM serving APIs, yet it fails immediately under full-duplex audio deadlines.
We measure this failure mode by running \texttt{Qwen3-Omni-30B-A3B-Instruct}~\cite{qwen3omni2025} on 69 spoken dialogue clips from Full-Duplex-Bench~\cite{fdb2024} across 6,675 network cells spanning 0\% to 15\% packet loss, Gilbert-Elliott burst lengths of 2, 5, and 8 packets, and link RTTs of 80\,ms and 150\,ms under reliable ARQ retransmission (\texttt{arq\_stall}).

\begin{figure}[t]
    \centering
    \includegraphics[width=\textwidth]{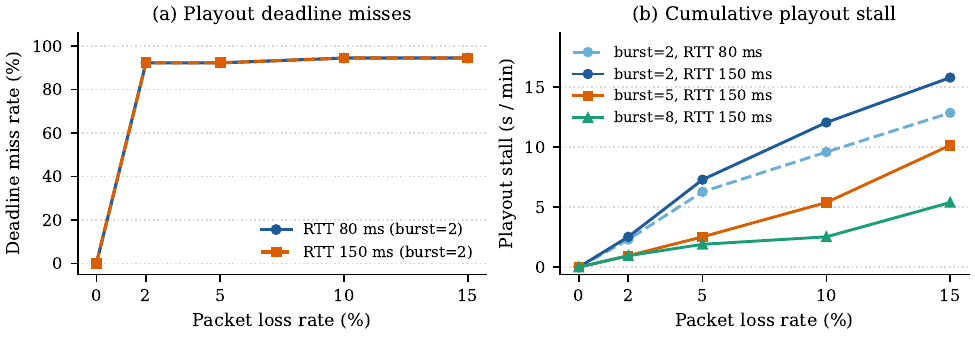}
    \caption{Impact of reliable ARQ retransmission on full-duplex audio playout across 69 dialogue clips (\texttt{Qwen3-Omni-30B-A3B-Instruct}). (a) Once packet loss is non-zero, playout deadline misses jump immediately above 92\% at both 80\,ms and 150\,ms RTT. (b) Cumulative playout stall grows from 0.95 to 15.79\,s/min, with shorter bursts producing more frequent retransmission stalls at a given average loss rate.}
    \label{fig:arq_stall}
\end{figure}

We find that reliable retransmission triggers \emph{ARQ stall cascades} whenever packet loss is non-zero.
At 0\% packet loss (8 evaluation cells), ARQ incurs 0.00\% deadline misses and 0.00\,s/min of playout stall.
Once packet loss rises to 2\%, deadline misses jump discontinuously to 92.27\% at 80\,ms RTT and remain between 92.27\% and 94.48\% across all 24 non-zero loss cells, with an overall non-zero mean of 92.82\%.
\cref{fig:arq_stall}(a) shows that this jump is invariant to link RTT: the 80\,ms and 150\,ms curves overlap almost identically from 2\% through 15\% loss.

The underlying mechanism is structural.
When one audio packet is lost on a reliable in-order stream, the receiver halts playout for at least one RTT while waiting for retransmission.
Because full-duplex playout advances on a fixed 80\,ms grid without skipping ahead on a reliable stream, that single wait shifts the playout timeline backward by one RTT.
Every subsequent frame in the utterance inherits this phase lag and crosses its original playout deadline, even if no further packets are lost.

Cumulative playout stall duration scales sharply with loss rate and loss frequency (\cref{fig:arq_stall}(b)).
For burst length 2 at 80\,ms RTT, cumulative stall rises from 2.30\,s/min at 2\% loss to 6.28\,s/min at 5\% loss, 9.59\,s/min at 10\% loss, and 12.85\,s/min at 15\% loss.
At 150\,ms RTT, burst-2 stall climbs further to 2.53\,s/min (2\% loss), 7.29\,s/min (5\%), 12.05\,s/min (10\%), and 15.79\,s/min (15\%).
Longer bursts (burst lengths 5 and 8) concentrate erasures into fewer distinct episodes, lowering stall to 0.95\,s/min at 2\% loss and 5.39\,s/min at 15\% loss (burst 8, 150\,ms RTT), yet still breaking natural conversation.
We note one measurement boundary: we report playout deadline misses and stall durations here because automated speech recognition word error rate on the raw benchmark clips saturates even at 0\% loss and does not isolate transport degradation.
These ARQ stall cascades directly motivate dropping reliable audio retransmission in our system design next.

\section{\sys Design}
\label{sec:design}

Faced with ARQ stall cascades, 100x audio-video payload asymmetry, and mid-utterance user barge-ins, systems builders naturally ask whether a clean, modular layer outside the GPU serving engine can solve WAN full-duplex delivery.
We design and build \sys to test this decoupled architecture directly.
\sys keeps the underlying multimodal serving engine completely unmodified and uses only off-the-shelf QUIC transport primitives and client-side playout control.

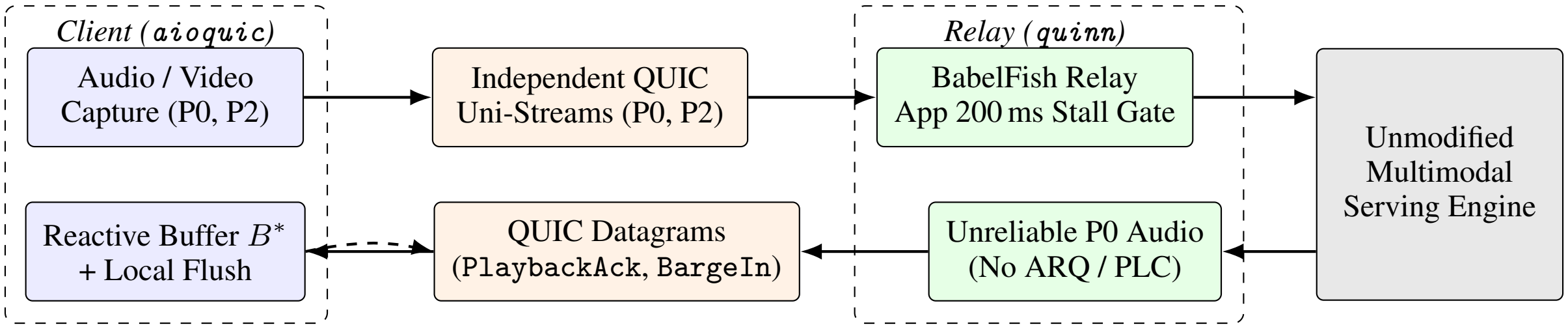
\begin{figure}[t]
\centering
\resizebox{0.96\textwidth}{!}{%
\begin{tikzpicture}[
    node distance=0.6cm and 1.1cm,
    box/.style={draw, rounded corners=2pt, align=center, font=\small, inner sep=5pt, minimum height=1.0cm},
    group/.style={draw, dashed, rounded corners=3pt, inner sep=8pt, fill=gray!5},
    arr/.style={-{Latex[length=2.2mm]}, thick},
    darr/.style={-{Latex[length=2.2mm]}, thick, dashed}
]
    \node[box, fill=blue!8, minimum width=2.8cm] (cap) {Audio / Video\\Capture (P0, P2)};
    \node[box, fill=blue!8, minimum width=2.8cm, below=0.55cm of cap] (buf) {Reactive Buffer $B^*$\\+ Local Flush};

    \node[box, fill=orange!10, minimum width=3.2cm, right=1.3cm of cap] (quic) {Independent QUIC\\Uni-Streams (P0, P2)};
    \node[box, fill=orange!10, minimum width=3.2cm, right=1.3cm of buf] (dgram) {QUIC Datagrams\\(\texttt{PlaybackAck}, \texttt{BargeIn})};

    \node[box, fill=green!10, minimum width=2.9cm, right=1.3cm of quic] (gate) {\sys Relay\\App 200\,ms Stall Gate};
    \node[box, fill=green!10, minimum width=2.9cm, right=1.3cm of dgram] (noarq) {Unreliable P0 Audio\\(No ARQ / PLC)};

    \node[box, fill=gray!18, minimum width=2.5cm, minimum height=2.55cm, right=1.1cm of $(gate.east)!0.5!(noarq.east)$] (llm) {Unmodified\\Multimodal\\Serving Engine};

    \draw[dashed, rounded corners=3pt] ($(cap.north west)+(-0.22,0.42)$) rectangle ($(buf.south east)+(0.22,-0.22)$);
    \node[font=\footnotesize\itshape, anchor=north] at ($(cap.north)+(0,0.40)$) {Client (\texttt{aioquic})};

    \draw[dashed, rounded corners=3pt] ($(gate.north west)+(-0.22,0.42)$) rectangle ($(noarq.south east)+(0.22,-0.22)$);
    \node[font=\footnotesize\itshape, anchor=north] at ($(gate.north)+(0,0.40)$) {Relay (\texttt{quinn})};

    \draw[arr] (cap.east) -- (quic.west);
    \draw[arr] (quic.east) -- (gate.west);
    \draw[arr] (noarq.west) -- (dgram.east);
    \draw[arr] (dgram.west) -- (buf.east);
    \draw[darr] (buf.east) to[out=12,in=168] (dgram.west);
    \draw[arr] (gate.east) -- (llm.west |- gate.east);
    \draw[arr] (llm.west |- noarq.east) -- (noarq.east);
\end{tikzpicture}%
}
\caption{Architecture of \sys. We decouple WAN delivery from the GPU serving engine using three modular components: unreliable P0 audio delivery, independent unidirectional QUIC streams with an application-level 200\,ms stall gate, and a reactive client-side playout buffer $B^*$ with local barge-in flush.}
\label{fig:arch}
\end{figure}

\subsection{Architecture Overview}
\label{sec:arch}

\Cref{fig:arch} shows the end-to-end architecture of \sys.
We split the system into a Python client over \texttt{aioquic} and a Rust relay server over \texttt{quinn} that sits in front of an unmodified multimodal serving engine.
By confining all WAN logic to the client and the relay, \sys deploys as a drop-in proxy without requiring custom GPU schedulers, KV-cache modifications, or kernel transport patches.
We release the complete \sys implementation, WAN evaluation harnesses, campus Wi-Fi traces, and plotting scripts as open-source software~\cite{chen2026babelfish}.
\sys rests on three decoupled design choices, each targeting one of the three challenges identified in \cref{sec:intro}.

\subsection{Design Choice 1: Unreliable Audio Delivery Without ARQ}
\label{sec:design_noarq}

To eliminate the 92.82\% ARQ stall cascades measured in \cref{sec:arq_stall}, \sys disables transport-level retransmission for P0 audio latents.
When a P0 audio packet is lost over the WAN, the client does not stall playout to wait for recovery; instead, it fills the missed 80\,ms slot using silence masking or codec-level packet loss concealment (PLC) and advances immediately to the next tick.
Dropping ARQ confines packet erasures to individual ticks and prevents a single loss event from shifting the entire utterance timeline past its playout deadlines.

\subsection{Design Choice 2: Stream-per-Object QUIC Relay With Application Stall Gating}
\label{sec:design_quic}

To separate tiny 160\,B P0 audio frames from 96\,KB P2 video frames without re-engineering QUIC congestion control, \sys adopts the Media over QUIC (MoQ) object-per-stream pattern~\cite{moq2024,rfc9000}.
We map every P0 audio object and every P2 video object onto its own unidirectional QUIC stream so packet loss on one object never triggers receive-side head-of-line blocking on another.
Lightweight control messages, specifically \texttt{PlaybackAck} (reporting the last played audio tick) and \texttt{BargeIn} (signaling user speech onset), travel on unreliable QUIC datagrams to minimize control latency.

To handle transient link stalls cleanly at the application layer, the \sys relay runs a lightweight stall gate.
The relay tracks inter-frame progress across incoming P2 video objects and drops newly arriving video frames whenever forwarding progress stalls past a 200\,ms threshold.
Because \sys treats the underlying QUIC library as a black box, it leaves \texttt{quinn} stream priorities at library defaults and does not bound the number of concurrent in-flight P2 streams already handed to the QUIC send buffer.
This keeps the relay compact and portable across standard QUIC implementations.

\subsection{Design Choice 3: Client-Side Reactive Playout Buffer and Local Flush}
\label{sec:design_buffer}

To manage WAN jitter and mid-utterance user barge-ins without modifying server-side inference state, \sys places playout control on the client.
At every tick, the client maintains a sliding estimate of packet arrival jitter $\sigma$ and combines it with the model's end-of-speech barge-in probability $p_{\text{barge}}$ to compute its lookahead buffer depth:
\begin{equation}
\label{eq:bstar}
B^* = \operatorname{clip}\!\left(z\sigma - \lambda p_{\text{barge}} C_{\text{waste}},\; B_{\min},\; B_{\max}\right),
\end{equation}
where $B_{\min}=80\,\text{ms}$ (one audio tick), $B_{\max}=320\,\text{ms}$ (four ticks), and $C_{\text{waste}}=100\,\text{ms}$ weights speculative compute wasted on interruption.
Intuitively, \cref{eq:bstar} expands playout buffering when WAN jitter rises and shrinks lookahead when the user is likely to interrupt.
When a user barge-in occurs, the client immediately flushes its local playout queue to cut off assistant audio and transmits a \texttt{BargeIn} datagram to the relay.

Together, these three design choices form a cohesive, serving-engine-agnostic architecture.
Next, we evaluate \sys across emulated WAN stress profiles and real dialogue traces to measure where this decoupled design holds up and where it breaks down.

\section{Evaluation}
\label{sec:eval}

We evaluate \sys on a single NVIDIA DGX Spark workstation using container-isolated Mahimahi network namespaces~\cite{mahimahi2015} and trace-driven discrete-event simulation.
Our evaluation answers two questions: first, whether \sys's stream-per-object QUIC relay isolates P0 audio from P2 video across competing flows and WAN bandwidth cliffs (\cref{sec:eval_transport}); and second, whether \sys's reactive client-side playout buffer reduces wasted compute across real barge-in dialogue traces (\cref{sec:eval_buffering}).

\subsection{Transport Evaluation Across WAN Cliffs and Competing Flows}
\label{sec:eval_transport}

We compare \sys against two widely deployed baselines: WebSockets over TCP and WebRTC via a local LiveKit media server~\cite{livekit2024}.
We replay four Mahimahi link profiles across five independent random seeds (120 total runs): a clean 10\,Mbps link (\texttt{stable}), a 10\,Mbps link shared with a competing TCP Cubic~\cite{ha2008cubic} flow (\texttt{cubic}), a 10\,Mbps link shared with a competing BBR~\cite{cardwell2017bbr} flow (\texttt{bbr}), and a four-stage bandwidth cliff (\texttt{cliff}) stepping from 10\,Mbps down to 500\,kbps, down to 20\,kbps, and back up to 5\,Mbps (modeled after commercial 5G handoff drops~\cite{lumos5g2020}).

\begin{table}[t]
\centering
\caption{Five-seed WAN transport comparison across link profiles (\texttt{stable} 10\,Mbps, competing \texttt{cubic} and \texttt{bbr} flows, and the four-stage \texttt{cliff} 10\,Mbps to 500\,kbps to 20\,kbps to 5\,Mbps). Values show five-seed means across whole-phase windows.}
\label{tab:n1_summary}
\resizebox{\textwidth}{!}{%
\begin{tabular}{lrrrrrrrrrrrr}
\toprule
 & \multicolumn{3}{c}{Stable (10\,Mbps)} & \multicolumn{3}{c}{Competing Cubic} & \multicolumn{3}{c}{Competing BBR} & \multicolumn{3}{c}{Bandwidth Cliff (all)} \\
\cmidrule(lr){2-4} \cmidrule(lr){5-7} \cmidrule(lr){8-10} \cmidrule(lr){11-13}
Transport & Underrun & p99.9 P0 & P2 & Underrun & p99.9 P0 & P2 & Underrun & p99.9 P0 & P2 & Underrun & p99.9 P0 & P2 \\
 & (\%) & (ms) & (fps) & (\%) & (ms) & (fps) & (\%) & (ms) & (fps) & (\%) & (ms) & (fps) \\
\midrule
WebSockets & 0.00 & 46.1 & 2.073 & 2.72 & 3,532.8 & 1.990 & 0.45 & 3,508.6 & 2.177 & 3.74 & 1,595.9 & 2.082 \\
WebRTC (LiveKit) & 0.00 & 112.3 & 2.083 & 2.72 & 26,284.3 & 1.023 & 4.41 & 30,733.7 & 3.053 & 8.01 & 51,400.5 & 0.582 \\
\sys & 0.13 & 122.0 & 2.083 & 2.75 & 4,762.9 & 0.620 & 3.34 & 4,679.8 & 3.547 & 5.66 & 75,139.4 & 0.578 \\
\bottomrule
\end{tabular}%
}
\end{table}

\begin{figure}[t]
    \centering
    \includegraphics[width=\textwidth]{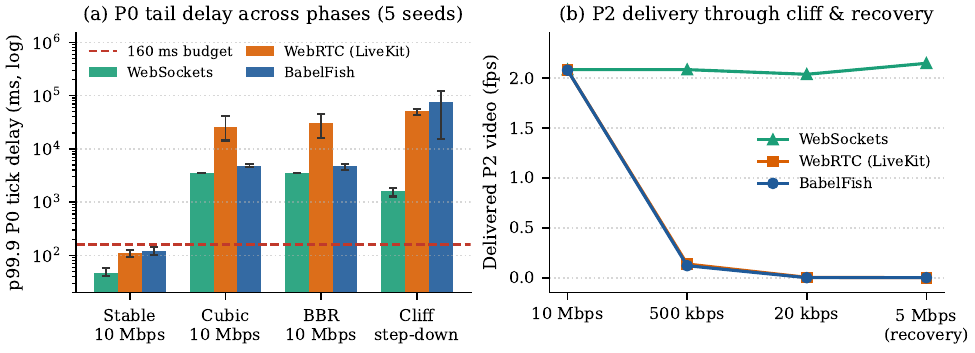}
    \caption{Five-seed transport performance across WAN stress profiles. (a) All three systems meet the 160\,ms P0 budget on a clean 10\,Mbps link, yet exceed it by one to three orders of magnitude under competing flows and bandwidth cliffs (error bars show min and max across five seeds). (b) Under the bandwidth cliff, WebRTC and \sys drop to 0.0\,fps video delivery at 20\,kbps and never recover during the 5\,Mbps recovery stage.}
    \label{fig:n1_cliff}
\end{figure}

\noindent\textbf{Clean links and isolated stalls.}
On benign links, \sys operates cleanly within the 160\,ms P0 playout budget.
\cref{tab:n1_summary} shows that on the stable 10\,Mbps link, WebSockets averages 46.1\,ms p99.9 P0 delay (0.00\% underrun, 2.073\,fps P2), WebRTC averages 112.3\,ms (0.00\% underrun, 2.083\,fps), and \sys averages 122.0\,ms (0.13\% underrun, 2.083\,fps).
When we inject an isolated synthetic 200\,ms link stall into the \sys relay, the application-level stall gate sheds one stale P2 video frame while delivering 125 of 125 P0 audio frames on time with zero acknowledgment violations.

\noindent\textbf{Collapse under competing flows and bandwidth cliffs.}
Under sustained congestion and bandwidth cliffs, every tested stack violates the 160\,ms P0 budget by one to three orders of magnitude.
With a competing Cubic flow (\cref{fig:n1_cliff}(a)), p99.9 P0 delay rises to 3,532.8\,ms for WebSockets, 4,762.9\,ms for \sys, and 26,284.3\,ms for WebRTC.
Competing BBR yields 3,508.6\,ms for WebSockets, 4,679.8\,ms for \sys, and 30,733.7\,ms for WebRTC.
On the four-stage bandwidth cliff, tail P0 delay explodes across all three systems.
WebSockets incurs 3.74\% mean underrun (2.67\% to 4.76\% across seeds) and 1,595.9\,ms mean p99.9 P0 delay (1,279.0 to 1,818.8\,ms).
WebRTC incurs 8.01\% mean underrun (6.48\% to 9.38\%) and 51,400.5\,ms mean p99.9 P0 delay (43,268.6 to 57,163.8\,ms).
\sys incurs 5.66\% mean underrun (4.26\% to 8.17\%) and 75,139.4\,ms mean p99.9 P0 delay (15,622.4 to 120,544.6\,ms across the five seeds).

\noindent\textbf{Root cause: post-cliff congestion lockup.}
Breaking the cliff into its four sub-stages exposes \emph{post-cliff congestion lockup}, where queued P2 video wedges the transport long after bandwidth returns (\cref{fig:n1_cliff}(b)).
When link capacity drops to 500\,kbps and 20\,kbps, both WebRTC and \sys fall to 0.000\,fps P2 delivery.
When capacity recovers to 5\,Mbps, neither WebRTC nor \sys recovers: both remain stuck at 0.000\,fps video across the entire recovery window on all five seeds, and WebRTC delivers zero P0 audio frames during recovery as well.

Relay counters from \sys pinpoint the exact failure mechanism.
In seed 1 of the cliff run, the \sys relay accepts 513 P2 video frames, forwards 512 onto separate unidirectional QUIC streams, and sheds only 1 frame via its application-layer stall gate.
Because \sys hands each 96\,KB video frame to \texttt{quinn} without wire-level stream priority or an explicit cap on concurrent in-flight P2 streams, hundreds of unfinished P2 streams accumulate inside the QUIC send buffer during the 500\,kbps and 20\,kbps stages.
Independent QUIC streams remove receive-side head-of-line blocking, yet all streams still contend for one shared connection-level congestion window at the sender.
Tiny 160\,B P0 audio streams therefore queue behind megabytes of stale video retransmissions that \sys never cancels via \texttt{RESET\_STREAM}, consuming the entire 5\,Mbps recovery window.

We disclose two experimental nuances.
First, WebSockets sustains 2.082\,fps P2 delivery across the cliff because TCP socket backpressure paces sender writes and drains buffered frames across stage boundaries, avoiding permanent lockup while still suffering 1.6\,s tail P0 delay (10x over budget).
Second, during analysis we identified a client boundary-tick cancellation artifact on clean barge-in transitions; this artifact does not affect the cliff P0 delay or 0.000\,fps recovery collapse above, which come directly from unbounded in-flight P2 queues.

\subsection{Reactive Buffering Evaluation and Server Scheduling Motivation}
\label{sec:eval_buffering}

To evaluate \sys's client-side adaptive playout buffer (\cref{eq:bstar}), we extract real end-of-speech probability trajectories $p_{\text{eos}}(t)$ from 100 spoken dialogues (median length 16.4\,s) and replay them in a discrete-event simulator across static depths $B=80\,\text{ms}$ to $480\,\text{ms}$ and barge-in rates of 20\%, 30\%, and 40\%.

\begin{figure}[t]
    \centering
    \includegraphics[width=\textwidth]{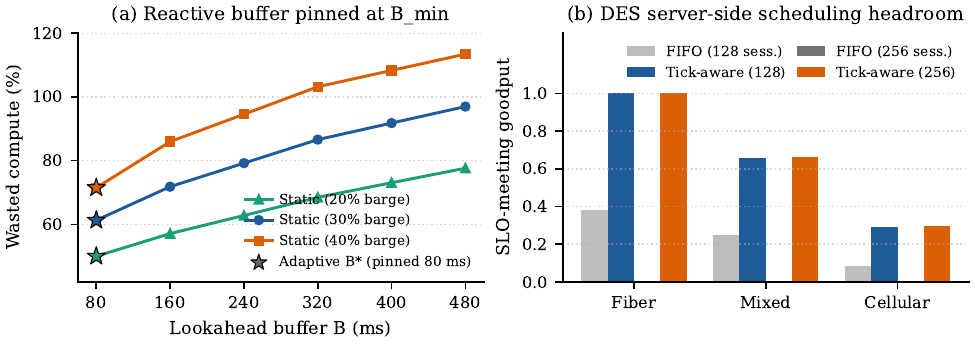}
    \caption{Trace-driven discrete-event evaluation of client-side buffering and server-side scheduling. (a) Across 100 real dialogue barge-in traces, \sys's reactive adaptive buffer $B^*$ stays pinned at $B_{\min}=80\,\text{ms}$ (stars) with 0.00\% compute savings over static $B=80\,\text{ms}$. (b) Unprofiled discrete-event simulation of server-side tick-aware scheduling indicates substantial multi-tenant SLO goodput headroom over FIFO at 128 and 256 sessions.}
    \label{fig:des_h2_h1}
\end{figure}

\noindent\textbf{Structural inertness of reactive client buffering.}
We find that \sys's reactive playout buffer is \emph{structurally inert} across every tested barge-in regime (\cref{fig:des_h2_h1}(a)).
Under static buffering at a 40\% barge-in rate, wasted speculative GPU compute climbs monotonically from 71.51\% at $B=80\,\text{ms}$ to 85.81\% at $B=160\,\text{ms}$ and 113.39\% at $B=480\,\text{ms}$ (exceeding 100\% because discarded tokens outnumber played tokens).
Across all four tested barge-in cells, however, \sys's adaptive policy $B^*$ remains pinned identically at $B_{\min}=80.0\,\text{ms}$ and delivers 0.00\% compute savings over the static one-tick floor.

This inertness stems from a scale mismatch between WAN jitter and discrete neural audio ticks.
In our trace-driven runs, the jitter term $z\sigma$ peaks at 68.1\,ms, which already sits below the single-tick floor $B_{\min}=80\,\text{ms}$.
Subtracting the barge-in penalty $\lambda p_{\text{barge}} C_{\text{waste}}$ pushes the unclamped target further below 80\,ms, so \cref{eq:bstar} clips $B^*$ to $B_{\min}$ on every tick.
Conversely, expanding a client playout buffer to absorb 400 to 500\,ms campus Wi-Fi bufferbloat spikes (\cref{sec:wifi}) violates conversational latency budgets and drives wasted compute above 100\%.

\noindent\textbf{Headroom from server-side tick-aware scheduling.}
Because client-side buffering lacks a viable operating window, we test the potential upside of moving scheduling onto the serving engine via an unprofiled discrete-event simulation comparing FIFO batching against an RTT-slack-aware tick scheduler across 64, 128, and 256 concurrent sessions on fiber-only (20\,ms RTT), mixed (20, 60, and 120\,ms RTT), and cellular-heavy links.
We emphasize that these numbers use nominal GPU step latencies without live multi-GPU hardware profiling, and we report them strictly as motivation for future server-side designs.

Across 11 of 12 simulated cells, tick-aware server scheduling beats FIFO by wide margins (\cref{fig:des_h2_h1}(b)).
At 64 sessions, SLO-meeting goodput rises from 0.859 to 1.000 on fiber, from 0.516 to 0.844 on mixed links, and from 0.188 to 0.797 on cellular-heavy links.
At 128 sessions, FIFO drops to 0.383 (fiber), 0.250 (mixed), and 0.086 (cellular), whereas tick-aware scheduling sustains 1.000, 0.656, and 0.289.
At 256 sessions, FIFO collapses to 0.000 goodput across all three network mixes, while tick-aware scheduling preserves 1.000 (fiber), 0.664 (mixed), and 0.297 (cellular).
These bounds confirm that sustaining multi-tenant full-duplex serving over heterogeneous WANs requires shifting control into the server serving engine.

\section{Lessons Learned and Open Systems Problems}
\label{sec:agenda}

Building and stressing \sys demonstrates that decoupling WAN transport and playout control from the multimodal serving engine solves only the easiest half of the problem.
Dropping ARQ eliminates the 92.82\% deadline miss cascade, and independent QUIC streams handle clean links and isolated 200\,ms stalls cleanly.
Under real WAN bandwidth cliffs, user barge-ins, and multi-tenant concurrency, however, \sys's modular boundary becomes the bottleneck.
We distill four open cross-layer systems problems that next-generation full-duplex serving architectures must solve.

\noindent\textbf{Problem 1: Wire-level priority scheduling and bounded in-flight video shedding.}
\cref{sec:eval_transport} shows that mapping audio and video onto independent QUIC streams fails under bandwidth cliffs when hundreds of stale 96\,KB video frames accumulate inside the transport send buffer.
Eliminating post-cliff congestion lockup requires coupling object staleness directly to QUIC wire primitives: enforcing strict transport-level priority for P0 audio over P2 video, capping concurrent in-flight P2 streams to a small constant (such as one active video frame per session), and issuing immediate wire-level \texttt{RESET\_STREAM} cancellations whenever a queued video frame expires or link capacity collapses.

\noindent\textbf{Problem 2: Server-side KV-cache rollback on user barge-in.}
\sys handles user barge-in purely by flushing the client playout queue.
Inside a real autoregressive full-duplex model, however, the server's KV cache has already advanced through speculative assistant tokens that the user never heard.
Leaving unheard tokens in the KV cache corrupts conversational state, while recomputing the entire dialogue prefix from scratch stalls the next 80\,ms tick.
Production serving engines need lightweight server-side KV-cache rollback synchronized with client \texttt{PlaybackAck} watermarks so inference rewinds cleanly to the exact last-heard audio tick without triggering a prefill stall.

\noindent\textbf{Problem 3: Multi-tenant tick-aware GPU scheduling under heterogeneous WANs.}
\cref{sec:eval_buffering} indicates that FIFO batching collapses to zero SLO-meeting goodput under high concurrency when sessions span fiber and cellular RTTs.
Realizing the simulated headroom on GPU clusters requires profiling real multimodal vision-plus-audio step latencies, incorporating per-session network slack into continuous batching iterations, and bounding vision encoding bursts so a single 96\,KB camera frame does not delay co-scheduled 80\,ms audio ticks.

\noindent\textbf{Problem 4: Loss-resilient neural audio coding without ARQ.}
Disabling ARQ in \sys removes retransmission stalls (\cref{sec:arq_stall}), yet leaves raw audio latents vulnerable to packet erasures under 5\% to 15\% wireless loss.
Because neural audio codecs organize acoustic tokens into hierarchical residual vector quantization layers, an open direction is selectively protecting the base semantic layer with lightweight forward error correction while allowing enhancement layers to degrade gracefully under loss.

\section{Related Work and Conclusion}
\label{sec:related}

\subsection{Related Work}
\label{sec:related_work}

Recent multimodal foundation models and real-time voice-vision deployments, including Moshi~\cite{moshi2024}, Qwen2.5-Omni~\cite{qwen2025qwen25}, Qwen3-Omni~\cite{qwen3omni2025}, Boson AI's Higgs Audio~\cite{bosonai2026higgs}, and OpenAI's Skydive~\cite{openai2026skydive}, establish native speech-to-speech and live video-to-speech interaction over continuous streams, yet public academic evaluations focus primarily on local loopback links without WAN transport stress.
Open-source reverse-engineered alternatives to Skydive, notably Freefall~\cite{boulanouar2026freefall,freefall2026webrtc}, document its WebRTC media wire protocol and modular voice-plus-screen interruption loop, enabling reproducible client-side experimentation despite Skydive's closed-source backend.
Datacenter LLM serving systems such as vLLM~\cite{kwon2023vllm}, SGLang~\cite{zheng2024sglang}, Sarathi-Serve~\cite{agrawal2024sarathi}, and DistServe~\cite{zhong2024distserve} optimize time-to-first-token, inter-token latency, and prefill-decode disaggregation over lossless cluster networks, leaving isochronous playout deadlines and WAN congestion unaddressed.
In networked media, WebRTC~\cite{webrtc2021,livekit2024}, QUIC~\cite{rfc9000}, and Media over QUIC~\cite{moq2024} provide low-latency transport primitives, while cellular measurement studies such as Lumos5G~\cite{lumos5g2020} document abrupt throughput cliffs on commercial wireless networks.
Our work bridges these two areas by building \sys to test how decoupled QUIC transport and client buffering interact with full-duplex multimodal serving under real WAN loss, bandwidth cliffs, and user barge-ins.

\subsection{Conclusion}
\label{sec:conclusion}

Full-duplex multimodal serving cannot be treated as a datacenter LLM workload placed behind an unmodified WAN transport.
Our measurements on \texttt{Qwen3-Omni-30B-A3B-Instruct}, live campus Wi-Fi traces, five-seed Mahimahi cliffs, and 100 real barge-in dialogues show that our modular decoupled system, \sys, eliminates 92.82\% ARQ deadline misses and passes clean-link and isolated-stall tests, yet breaks down under real bandwidth cliffs (15.6 to 120.5\,s tail audio delay and 0.0\,fps video recovery) and exhibits structurally inert client-side adaptive buffering (0.00\% compute savings).
Overcoming these bottlenecks requires moving beyond decoupled proxies toward serving systems that co-design wire-level QUIC shedding, server-side KV-cache rollback, and WAN-slack-aware GPU tick scheduling.


\bibliographystyle{plain}
\bibliography{refs}

\end{document}